\documentclass[aps,prb,reprint,superscriptaddress]{revtex4-2}
\usepackage{graphicx}
\usepackage{amsmath}
\usepackage{bm}
\usepackage{amssymb}
\usepackage{hyperref}
\usepackage{xcolor}
\usepackage{siunitx}
\usepackage{orcidlink}

\usepackage{xcolor}

\begin{document}

\title{
N\'eel-vector control of Majorana edge modes and transport in altermagnet--superconductor hybrids
}

\author{Dawid Bugajewski\orcidlink{0009-0002-2327-6037}}
\email{d.bugajewski@student.uw.edu.pl}
\affiliation{Faculty of Physics, University of Warsaw, ul. Pasteura 5, 02–093 Warszawa, Poland}
\affiliation{International Research Centre MagTop, Institute of Physics,
Polish Academy of Sciences, Aleja Lotnikow 32/46, PL-02668 Warsaw, Poland}

\author{Tomasz Dietl\orcidlink{0000-0003-1090-4380}}
\email{dietl@MagTop.ifpan.edu.pl}
\affiliation{International Research Centre MagTop, Institute of Physics,
Polish Academy of Sciences, Aleja Lotnikow 32/46, PL-02668 Warsaw, Poland}

\author{Jakub Tworzydło\orcidlink{0000-0003-3410-5460}}
\email{Jakub.Tworzydlo@fuw.edu.pl}
\affiliation{Faculty of Physics, University of Warsaw, ul. Pasteura 5, 02–093 Warszawa, Poland}

\date{\today}

\begin{abstract}
Altermagnet--superconductor hybrids are promising platforms for realizing Majorana edge modes without an external magnetic field because they combine spin-split electronic bands with zero net magnetization. 
We investigate how the orientation of the N\'eel vector $\mathbf{N}$ affects the topological edge states of a two-dimensional $d$-wave altermagnet with anisotropic hopping, Rashba spin--orbit coupling, and proximity-induced $s$-wave superconductivity.
Rotating the N\'eel vector can reverse the chirality of one zero-momentum Majorana edge mode and create an additional particle--hole-related pair of zero-energy crossings at finite momentum.
This boundary reconstruction changes the number of zero-energy edge crossings in the ribbon from two to four while the bulk remains gapped and its Chern number is unchanged.
We identify corresponding signatures in the ballistic thermal and electrical conductances, including a crossover between the one- and two-channel thermal scales, a strongly directional electrical response, and Fabry-P\'erot-type oscillations as functions of the N\'eel-vector orientation.
These results establish the N\'eel vector as a control parameter for Majorana edge modes in altermagnet--superconductor hybrids and provide transport signatures of the boundary reconstruction.
\end{abstract}

\maketitle 
\section{Introduction}\label{sec1}

Altermagnets are a recently identified class of magnetic materials \cite{Smejkal:2022_PRX,Smejkal:2020_Science,Smejkal:2022_PRX_2}. They combine vanishing net magnetization with broken time-reversal symmetry, manifested by anisotropic spin splitting of the electronic bands, and therefore offer an appealing alternative to ferromagnets and conventional Kramers antiferromagnets. This magnetic order has been classified within the spin-group formalism \cite{Smejkal:2022_PRX} and observed experimentally in insulators \cite{Asai:2026_PRM,Wei:2025_PRM}, semiconductors \cite{Osumi:2024_PRB,Krempasky:2024_Nat}, and metals \cite{Ding:2024_PRL,Yang:2025_NatComm}. Altermagnetism occurs not only in bulk crystals but also in low-dimensional structures, including thin films of La$_2$O$_3$Mn$_2$Se$_2$ \cite{Asai:2026_PRM,Wei:2025_PRM}; it has also been predicted for wurtzite MnSe \cite{Grzybowski:2024_Nanoscale}.

Interfacing altermagnetism and superconductivity is a rapidly expanding field of theoretical studies \cite{Chakraborty:2025_PRL,Chi:2023_PRB,Giil:2024_PRB,Yang:2026_npjQM,Parshukov:2025_arXiv,Mazin:2025_APS,Wu:2025_PRL,Beenakker:2023_PRB,Chakraborty:2024_PRB,Zhang:2024_NatComm}. In particular, two-dimensional altermagnet-superconductor (AM-SC) hybrids have been proposed as promising platforms for topological superconductivity \cite{Ghorashi:2024_PRL,Zhu:2023_PRB,Li:2023_PRB,Alam:2026_PRB,Hadjipaschalis:2025_PRB,Hodge:2026_APSOpenSci,Chatterjee:2025_PRB}. The combination of superconducting pairing, $d$-wave altermagnetism and Rashba spin-orbit coupling (SOC) can lead to the emergence of Majorana quasiparticles on the system's boundaries without the need for nonzero net magnetization or an external magnetic field \cite{Ghorashi:2024_PRL}. This is a potential advantage for the experimental realization and control of Majorana zero modes and their proposed applications in quantum computing, already considered in connection with altermagnetism \cite{Tjernshaugen:2026_arXiv,Hodge:2026_APSOpenSci}.
A crucial issue in relation to these prospects is the ability to externally tune and manipulate the topological states. Among the proposed ways to achieve this goal are, for instance, rotating a semiconducting wire with strong SOC on an altermagnetic platform \cite{Hadjipaschalis:2025_PRB}, manipulating higher-order topological superconductivity (Majorana corner modes) via the N\'eel-vector direction and uniaxial strain in structures consisting of altermagnets, superconductors and topological insulators \cite{Li:2023_PRB,Li:2024_PRB}, or electric-field steering of Majoranas in systems based on fully compensated ferrimagnets, also exhibiting no net magnetization \cite{Li:2026_CPS}. 

In this article, we propose a mechanism of controlling Majorana edge states in a two-dimensional altermagnet-superconductor hybrid via the N\'eel vector representing the direction of altermagnetically aligned lattice spins. More precisely, we consider a tight-binding model of a two-dimensional structure consisting of a $d$-wave altermagnetic layer with Rashba SOC and anisotropic hopping, and an $s$-wave superconducting layer. Importantly, the altermagnet's lattice anisotropy does not need to be intrinsic, and it can potentially be produced in experiments by strain resulting from, e.g., placing the system on a piezoelectric insulator. We extend the model proposed, e.g., in Ref.~\cite{Ghorashi:2024_PRL} by allowing for an arbitrary direction of $\mathbf{N}$, which turns out to have a crucial impact on the topological modes. Changing the N\'eel-vector direction can impact the edge states' velocities (both magnitudes and signs -- chirality inversion of a Majorana edge mode can be achieved), as well as the {\it number} of zero-energy edge crossings -- depending on the orientation of $\mathbf{N}$, the ribbon may host two or four such crossings. The additional particle-hole-related pair appears at finite momentum through a boundary reconstruction that, in the regime studied here, leaves the bulk gap open and the Chern number unchanged.
We therefore establish $\mathbf{N}$ as a knob to control the edge transport in AM-SC hybrids. Importantly, manipulating the N\'eel-vector direction is experimentally possible in altermagnets, e.g. by cooling the sample from a temperature above the N\'eel temperature $T_{\mathrm{N}}$ in an external magnetic field in order to fix a desired, approximately uniform domain structure (see e.g. \cite{Kriegner:2016_NatComm}), as well as by applying a strong enough magnetic field and rotating it (e.g. \cite{Gonzalez:2024_npjSpin}). Also, a promising mechanism in the context of the presented results is the recently postulated possibility to exert torque on $\mathbf{N}$ by passing a supercurrent in AM-SC hybrids \cite{Vakili2026_arXiv}.

Secondly, we propose that the described correlation between the lattice spins' direction and the properties of edge states may serve as a way to probe the boundary reconstruction in AM-SC hybrids by means of quantum transport measurements. We calculate how the thermal and electrical conductances of an AM-(AM+SC)-AM junction, mediated by zero-energy edge states, depend on $\mathbf{N}$.
The transport properties of the system turn out to be strongly dependent on the edge states' structure, similarly to the case of a Fu-Kane-type hybrid \cite{DonisVela:2021_NewJPhys}, where the momentum $\mathbf{K}$ of Cooper pairs plays a role analogous to that of the N\'eel vector. 
More precisely, (1) the thermal conductance crosses over between the one- and two-channel scales while the electrical response becomes strongly directional, and (2) for some configurations of $\mathbf{N}$, the system exhibits Fabry-P\'erot-type oscillations of both thermal and electrical conductance, resulting from interference involving the finite-momentum edge modes and the counterpropagating central Majorana mode on one boundary of the system.

The remainder of the paper is organized as follows. Section~\ref{sec2} introduces the model, its symmetries, and its topological classification. Section~\ref{sec3} describes the effect of N\'eel-vector rotation on the Majorana modes. Sections~\ref{sec4} and \ref{sec5} present the transport signatures, with Sec.~\ref{sec5} focusing on the conductance oscillations. In the concluding Section~\ref{sec6}, some comments on possible material realizations of the considered hybrid are also provided.

\section{Model}\label{sec2}

We consider an anisotropic two-dimensional altermagnetic lattice with proximity-induced superconductivity, described by the Bogoliubov--de Gennes (BdG) Hamiltonian written in the Nambu basis $(c_{\mathbf{k}\uparrow},\,\,c_{\mathbf{k}\downarrow},\,\,c^{\dagger}_{-\mathbf{k}\uparrow},\,\,c^{\dagger}_{-\mathbf{k}\downarrow})^T$
\begin{align}\label{ham2}
\nonumber\mathcal H_\text{{BdG}}&(\mathbf{k})=[2t(2-\cos k_x-b_1\cos k_y)-\mu]\tau_z\sigma_0\\
\nonumber&+\alpha[(\sin k_x)\tau_z\sigma_y-(\sin k_y)\tau_0\sigma_x]+\Delta\tau_y\sigma_y\\
\nonumber&-(b_x\tau_z\sigma_x+b_y\tau_0\sigma_y+b_z\tau_z\sigma_z)+2t_1(\cos k_x\\
&-\cos k_y)(N_x\tau_z\sigma_x+N_y\tau_0\sigma_y+N_z\tau_z\sigma_z),
\end{align}
where lattice constant is set to unity, $t$ is the hopping amplitude, $b_1$ parametrizes the lattice anisotropy, $\mu$ is the chemical potential, $\alpha$ is the Rashba spin--orbit-coupling strength, and $\Delta$ is the proximity-induced superconducting pair potential. Hopping $t>0$ corresponds to a conduction, while $t<0$ -- to a valence-type band. The vector $\mathbf{b}=(b_x,b_y,b_z)$ describes the Zeeman splitting produced by an external field; unless stated otherwise, we set $\mathbf{b}=0$. The final term describes altermagnetic spin splitting, with amplitude $t_1$ and N\'eel-vector direction $\mathbf{N}=(N_x,N_y,N_z)$. We parametrize this unit vector as $\mathbf{N}=(\sin\theta\cos\phi,\sin\theta\sin\phi,\cos\theta)$. The Pauli matrices $\bm{\tau}$ and $\bm{\sigma}$ act in particle--hole and spin space, respectively. The model has particle--hole symmetry $\mathcal P=\tau_xK$ but lacks time-reversal symmetry and therefore belongs to symmetry class D.

\begin{figure}
\centering
\includegraphics[width=0.49\textwidth]{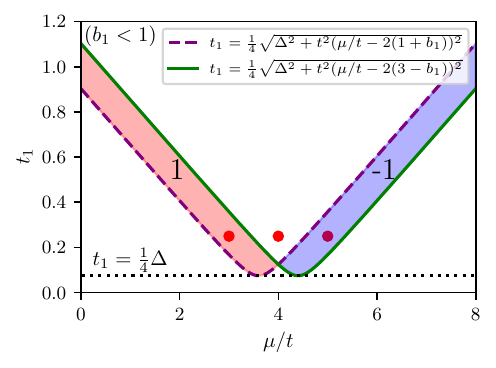}
\caption{Topological phase diagram of Eq.~(\ref{ham2}) for
$b_1=0.8$, $\Delta=0.3$, $t=1$, and the gapped N\'eel-vector sector
$\theta<\pi/2$. The two curves are the analytic bulk-gap-closing
conditions at the $X$ and $Y$ points, Eqs.~(\ref{2}) and (\ref{3}).
The shaded regions have Chern number $\mathcal C=1$ for $\mu<4t$ and
$\mathcal C=-1$ for $\mu>4t$. Red symbols mark representative
parameter points at which the Chern number was calculated numerically.}

\label{tpd}
\end{figure}

Let us first consider the case $\mathbf{b}=0$. If the lattice is isotropic ($b_1=1$), the system exhibits topological phase transition at points $X=(\pi,0)$ and $Y=(0,\pi)$ of the Brillouin zone for the same values of parameters due to symmetry. This leads to vanishing total Chern number due to opposite contributions from both points. However, for an anisotropic lattice ($b_1\neq 1$), the equivalence of X and Y points is lifted. As a consequence, the model becomes topologically nontrivial for a certain range of parameters for which topological phase transition occurred at only one of them. The boundaries of topologically nontrivial regions in the parameter space correspond to gap closing at $Y$ or $X$, which is represented by equation det$\mathcal H_\text{{BdG}}(\mathbf{k}=Y)=0$ or det$\mathcal H_\text{{BdG}}(\mathbf{k}=X)=0$, respectively. The resulting topological phase diagram is presented in Fig.~\ref{tpd}, with boundaries of topologically-nontrivial regions given by 
\begin{eqnarray}\label{2}
t_1&=\frac14\sqrt{\Delta^2+t^2(\mu/t-2(1+b_1))^2},\\\label{3}
t_1&=\frac14\sqrt{\Delta^2+t^2(\mu/t-2(3-b_1))^2}.
\end{eqnarray}
The value of Chern number $\mathcal C=\pm 1$ for $\mu\lessgtr 4t$ and $b_1<1$ was calculated numerically for 3 sample points (red dots on fig.~\ref{tpd}) using a method analogous to \cite{Sliwa:2024_PRB}, based on \cite{Fukui:2005_JPhysSocJap}, that is by dividing the Brillouin zone $[-\pi,\pi[^2$ into small square tiles $l$ of edges $\mathbf{k}_{l}^{(1,2,3,4)}:=\mathbf{k}_l,\mathbf{k}_l+\Delta k\,\mathbf{e}_x,\mathbf{k}_l+\Delta k\,\mathbf{e}_x+\Delta k\,\mathbf{e}_y,\mathbf{k}_l+\Delta k\,\mathbf{e}_y$ ($\Delta k\ll\pi$) and using the formula
\[
\mathcal C\approx\frac{1}{2\pi}\sum\limits_{l}\Im\left(\mathrm{Tr}\left(\prod_{i=1}^4V\left(\mathbf{k}_l^{(i)}\right)V^{\dagger}\left(\mathbf{k}_l^{(i)}\right)\right)\right),
\]
where columns of matrices $V\left(\mathbf{k}_l^{(i)}\right)$ are eigenvectors of (\ref{ham2}) for $\mathbf{k}=\mathbf{k}_l^{(i)}$.
For $b_1>1$, the sign of $\mathcal C$ is reversed in all regions. Although the phase boundaries in Fig.~\ref{tpd} do not depend on the Rashba coupling, $\alpha\ne 0$ is required to open a bulk gap and hence to define the Chern number. The gap-closing conditions at $X$ and $Y$ are independent of $\mathbf{N}$, but the sign of $\mathcal C$ is opposite for $\theta<\pi/2$ and $\theta>\pi/2$. As discussed in Appendix~\ref{seca3}, these two gapped regions are separated by a gapless neighborhood of $\theta=\pi/2$. Figure~\ref{tpd} shows $\mathcal C$ for the gapped region with $\theta<\pi/2$.

In the case $\mathbf{b}\neq 0$, the gap-closing conditions det$\mathcal H_\text{{BdG}}(\mathbf{k}=Y)=0$, det$\mathcal H_\text{{BdG}}(\mathbf{k}=X)=0$ become $\mathbf{N}$-dependent. An explicit calculation gives then $(\mathbf{b}-4t_1\mathbf{N})^2=\Delta^2+(\mu-2t(1+b_1))^2$ and $(\mathbf{b}+4t_1\mathbf{N})^2=\Delta^2+(\mu-2t(3-b_1))^2$, respectively. Notice that for $\mathbf{b}=0$, equations (\ref{2}), (\ref{3}) are recovered. We conclude that whether a considered AM-SC hybrid placed in an external magnetic field exhibits topological superconductivity (in the sense that $\mathcal C\neq 0$) may depend on the details of the antiferromagnetic ordering of spins. In the sequel, however, we focus on the case $\mathbf{b}=0$, to investigate topological phenomena present without the need to apply external field.

We now set $\mathbf{b}=0$ and, for simplicity, consider $\theta\in[0,\pi/2]$. For $\theta\neq0$, the band structure need not be symmetric about $\Gamma$, and the bulk gap can close at sufficiently large $\theta$ [see Fig.~\ref{bands} for $\theta=4\pi/9$]. We determine the range of gapped N\'eel-vector orientations by evaluating $\det\mathcal H_{\mathrm{BdG}}(\mathbf{k})$ on a Brillouin-zone mesh with spacing $\Delta k$. A positive determinant at every sampled momentum corresponds to two positive- and two negative-energy bands. Otherwise, electron- and hole-like bands cross the Fermi level at momenta related by particle--hole symmetry.

\begin{figure}
\includegraphics[width=0.47\textwidth]{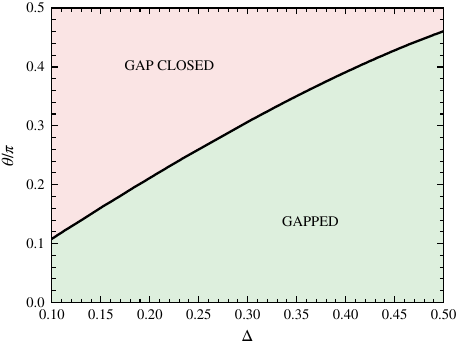}
\caption{Bulk-gap existence as a function of the superconducting pair potential $\Delta$ and the polar angle $\theta$ of the N\'eel vector 
for $\mu=-2.6$, $t=-0.5$, $\alpha=0.3$, $b_1=0.8$, and $\phi=0$.
The black curve defines the bulk gap-closing angle $\theta_g(\Delta)$; the region below it is gapped. 
A Brillouin-zone mesh with $\Delta k=\pi/200$ and an angular resolution $\Delta\theta=\pi/3000$ were used. 
For each parameter set, $t_1$ was adjusted to remain near the middle of the $\mathcal C\neq0$ interval defined by Fig.~\ref{tpd}.
This figure tracks the existence of a bulk gap and is not itself a Chern-number phase diagram.}

\label{fig2}
\end{figure}

\begin{figure}
\includegraphics[width=0.47\textwidth]{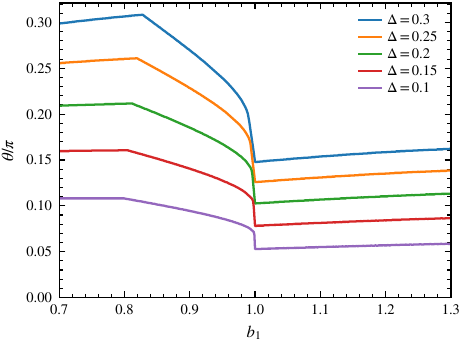}
\caption{Bulk gap-closing angle $\theta_g$ as a function of hopping anisotropy $b_1$ 
for several values of the superconducting pair potential $\Delta$. 
The remaining parameters are $\mu=-2.6$, $t=-0.5$, $\alpha=0.3$, and $\phi=0$. 
A Brillouin-zone mesh with $\Delta k=\pi/400$ and angular resolution $\Delta\theta=\pi/3000$ were used. 
As in Fig.~\ref{fig2}, $t_1$ was adjusted along each parameter path to remain in the $\mathcal C\neq0$ region at small $\theta$.}

\label{fig3}
\end{figure}

It turns out that, as intuitively expected, higher values of the order parameter $\Delta$ correspond to a larger bulk gap-closing angle
$\theta_g\in[0,\pi/2]$, see Fig.~\ref{fig2}. Here $\theta_g$ denotes the first angle at which the bulk gap closes and is distinct from 
the edge-reconstruction angle $\theta_c$ introduced in Sec.~\ref{sec3}. Also, the behavior of $\theta_g$ turns out to be qualitatively 
different for $b_1<1$ and $b_1>1$, as indicated in Fig.~\ref{fig3}. These figures delimit the bulk-gapped angular window along the 
parameter paths specified in their captions.

\section{N\'eel-vector-controlled chirality inversion of Majorana modes}\label{sec3}

\begin{figure*}[t]
    \centering
    \includegraphics[width=\textwidth]{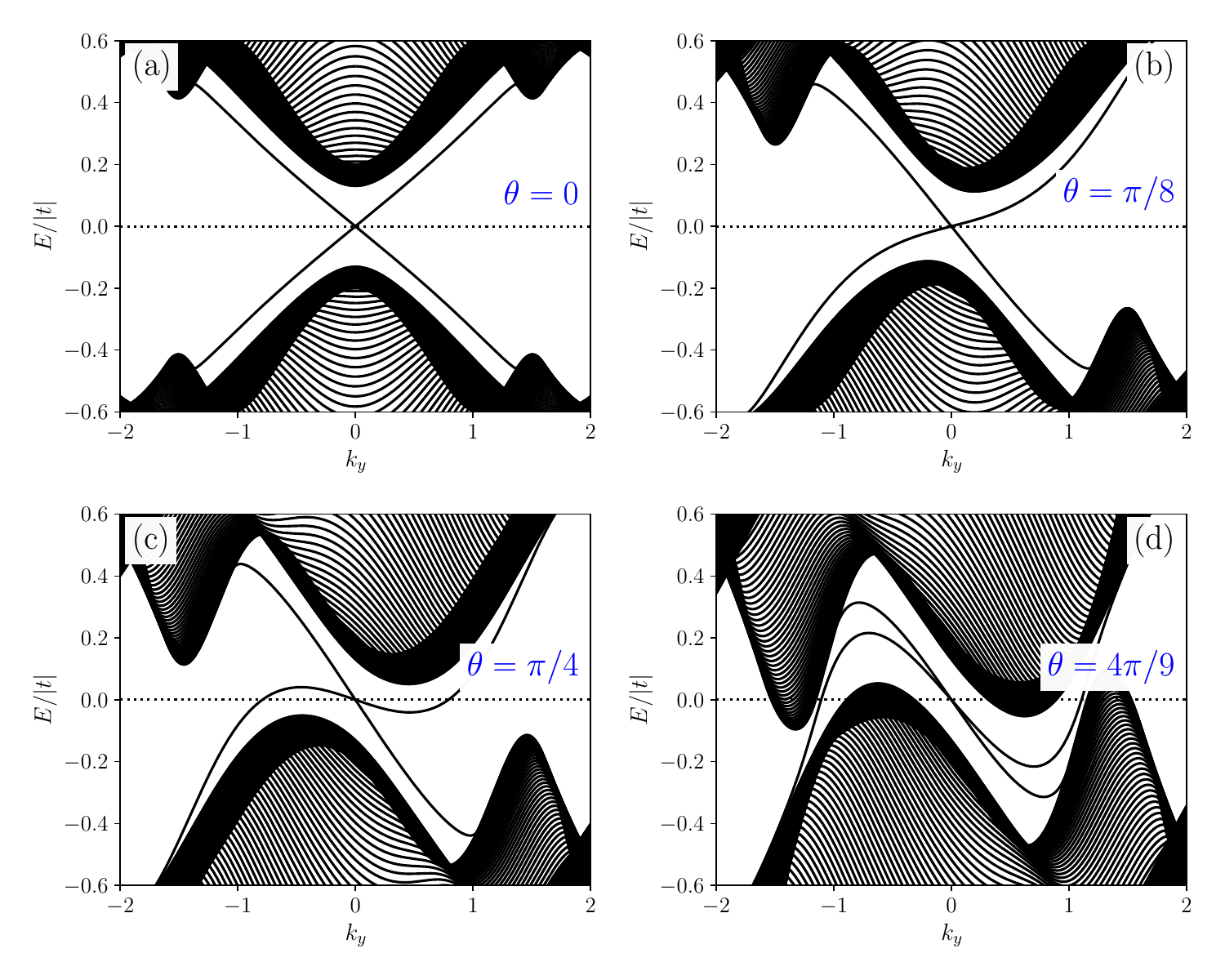}
    \caption{Evolution of the ribbon spectrum under rotation of the N\'eel vector. 
    The ribbon is infinite along $y$, has width $W=150$ along $x$, and is described by Eq.~(\ref{ham2}) 
    with $\mu=-2.6$, $t_1=0.15$, $t=-0.5$, $\alpha=0.3$, $b_1=0.8$, $\phi=0$, and $\Delta=0.3$.
(a) For $\theta=0$, the two $k_y=0$ Majorana edge crossings have opposite velocities. 
(b) At $\theta=\pi/8$, the edge dispersion becomes asymmetric in $k_y$. 
(c) At $\theta=\pi/4$, one branch has reversed chirality at $k_y=0$ and an additional particle--hole-related pair of zero-energy crossings is present at finite $k_y$. 
(d) At $\theta=4\pi/9$, the bulk gap is closed. 
Panels (a)--(c) illustrate the boundary reconstruction that occurs before the loss of the bulk gap.}
    
    \label{bands}
\end{figure*}

We now restrict ourselves to the topologically nontrivial regime of model (\ref{ham2}) with no external magnetic field and assume $\phi=0$, $\theta\in[0,\pi/2)$ for simplicity. We consider a ribbon of finite width $W$ in the $x$ direction, translationally invariant along $y$. For $\theta=0$, the system's spectrum hosts a single pair of Majorana edge branches, one related to each boundary, consistent with bulk-edge correspondence for $|\mathcal C|=1$. We assume $W$ is large enough so that the probability amplitude of each topological state is negligible on the other boundary of the system (the edge modes are uncoupled). For the N\'eel vector perpendicular to the lattice, $\mathbf{N}||\mathbf{e}_z$, the whole band structure is even in $k_y$, and the central Majorana crossings have opposite velocities $v_y=\partial E/\partial k_y|_{E=0}$ [$\theta=0$ in Fig.~\ref{bands}(a)]. A similar tight-binding type calculation \cite{kwant} reveals, however, that for a nonzero component of $\mathbf{N}$ in the $xy$ plane (the $x$ direction since $\phi=0$), this symmetry of the Majorana modes is lifted [Fig.~\ref{bands}(b), $\theta=\pi/8$]. If $\mathbf{N}$ is rotated even further, the edge spectrum is reconstructed -- the velocity of one of the central Majorana modes changes sign [Fig.~\ref{bands}(c), $\theta=\pi/4$], and two particle-hole-related finite-momentum zero-energy crossings appear on one of the boundaries. We denote the angle at which this central mode's velocity vanishes by $\theta_c$, the boundary-reconstruction angle. Crucially for the later considerations, the additional modes appearing at the Fermi level have nonzero values of quasimomentum $k_y$ and charge expectation values $\propto\langle\tau_z\rangle$. One has to remain careful, however, since too high a value of $\theta$ may result in bulk gap closing [Fig.~\ref{bands}(d), $\theta=4\pi/9$]. Importantly, for the parameters shown, $\theta_c<\theta_g$, so the presented edge reconstruction occurs within a gapped-bulk phase and {\it without} a change in the Chern number -- the signed number of zero-energy crossings $\sum_{E_i=0}\mathrm{sgn}\,v_y^{(i)}$ on each boundary stays the same.

Interestingly, the square-root dependence of the additional finite-momentum modes' quasimomenta on $\theta$ follows from the local edge dispersion near $\theta_c$ and is tested numerically in Fig.~\ref{appb} of Appendix~\ref{seca2}. The particle-hole symmetry $E(-k_y)=-E(k_y)$ of the Majorana branch gives the following third-order approximation of its dispersion relation: $E_{\mathrm{edge}}(k_y,\theta)\approx v_y(\theta)k_y+\gamma(\theta)k_y^3$. Therefore the finite-momentum zero-energy crossings correspond to $k_y(\theta)=\pm\sqrt{-v(\theta)/\gamma(\theta)}$. Now, since $v(\theta_c)=0$, $v(\theta)/\gamma(\theta)$ is proportional to $\theta-\theta_c$ up to the first order in $\theta-\theta_c>0$, which leads to $k_y\approx\pm\mathcal A\sqrt{\theta-\theta_c}$. $\mathcal A$ denotes some constant coefficient, which can be extracted from the tight-binding data, see App.~\ref{seca2}. The above argument also justifies why both finite-momentum modes propagate in the same direction, opposite to the one of the corresponding Majorana crossing -- their velocities, within the above approximation, are equal to $v_y=v(\theta)+3\gamma(\theta)k_y^2=-2v(\theta)$.

To describe this N\'eel-vector-controlled chirality inversion of one of the Majoranas more precisely, an analytical calculation of the edge states' properties can be performed in the continuum approximation. We restrict ourselves to the vicinity of the $X$ point of the Brillouin zone: we expand $\mathcal{H}_{\mathrm{BdG}}$ to the second order in $q_x:=k_x-\pi$ ($\sin(k_x)\approx-q_x$, $\cos(k_x)\approx-1+\frac12q_x^2$) and substitute $q_x\rightarrow-\mathrm{i}\partial_x$. We then take $k_y=0$ and solve exactly the obtained Schr\"odinger equation
\begin{eqnarray}\label{schr}
\mathcal H^{\mathrm{(cont.)}}_\text{BdG}(\pi-\mathrm{i}\partial_x,0)|\Psi\rangle=0
\end{eqnarray}
for states vanishing at the given boundary and decaying exponentially away from it ($\Psi\propto\sum_{\lambda}\exp(\lambda x)\Psi^{(\lambda)}_0$). This way we determine the four-component Nambu spinors $|\Psi\rangle_{1,2}$ corresponding to two central Majorana crossings at the Fermi level. Their velocities can be then expressed, using the Hellman-Feynmann theorem, as 
\begin{eqnarray}\label{vel0}
v_{y}^{(1,2)}=-\alpha\,\,_{1,2}\langle\Psi|\tau_0\sigma_x|\Psi\rangle_{1,2}
\end{eqnarray}
(see Appendix~\ref{seca1}). We find that for $j=1,2$,
\begin{eqnarray}\label{vel}
    v_{y}^{(j)}=(-1)^j\alpha\sum\limits_{\lambda,\lambda'\in\Lambda_j(\pm\Delta)}\frac{\xi^{(\lambda')*}\xi^{(\lambda)}(\mathbf{u}^{\dagger}_{\lambda',\pm\Delta}\sigma_x\mathbf{u}_{\lambda,\pm\Delta})}{\lambda'^*+\lambda},
\end{eqnarray}
where ($\beta:=2t(3-b_1)-\mu$)

\begin{align}\label{35}
\mathbf{u}_{\lambda,\pm\Delta}:=\left[\begin{array}{l} 
\pm\Delta-\alpha\lambda+t_1(\lambda^2+4)\sin\theta\\
\lambda^2t+\beta-t_1(\lambda^2+4)\cos\theta\\
\end{array}\right],
\end{align}
$\Lambda_j(\Delta)$ is the set of solutions to 
\begin{eqnarray}\label{quartic}
0=(\lambda^2t+\beta)^2-t_1^2(\lambda^2+4)^2+(\alpha\lambda-\Delta)^2
\end{eqnarray}
satisfying $\Re((-1)^j\lambda)<0$, and $\xi^{(\lambda)}$ are defined by
\begin{eqnarray}\label{uklad}
\sum\limits_{\lambda\in\Lambda_j(\pm\Delta)}\xi^{(\lambda)}\mathbf{u}_{\lambda,\pm\Delta}=0,
\end{eqnarray}
\begin{align}\label{normalisation}
\sum\limits_{\lambda,\lambda'\in\Lambda_j(\pm\Delta)}\frac{\xi^{(\lambda')*}\xi^{(\lambda)}(\mathbf{u}^{\dagger}_{\lambda',\pm\Delta}\mathbf{u}_{\lambda,\pm\Delta})}{\lambda'^*+\lambda}\left.\right.=(-1)^{j+1}.
\end{align}
Details of the calculation are provided in Appendix~\ref{seca1}. The sign in $\pm\Delta$ is uniquely determined for a given edge state by the condition that $\Lambda_j(\pm\Delta)$ is a three-element set. In the considered $|\mathcal C|=1$ regime, always exactly one of the sets $\Lambda_j(\Delta)$, $\Lambda_j(-\Delta)$ satisfies this condition. If there was no topological gap at point $X$, both of these sets would be two-element, and the corresponding two-dimensional linear equation (\ref{uklad}) would not possess a nontrivial solution, which corresponds to the lack of central Majorana crossings. 

The correlation between the cardinalities of $\Lambda_j(\pm\Delta)$ and the Chern number can be further justified the following way: the change of cardinality of a set $\Lambda_j$ corresponds to the real part of one of the solutions to (\ref{quartic}) changing sign or, in other words, the existence of a purely imaginary solution $\lambda$ -- which physically means bulk gap closing. Hence the cardinalities of $\Lambda_j(\Delta)$, $\Lambda_j(-
\Delta)$ are the system's topological invariants and determine the existence of topological modes.

\begin{figure}
\hskip -1 cm
\includegraphics[width=\columnwidth]{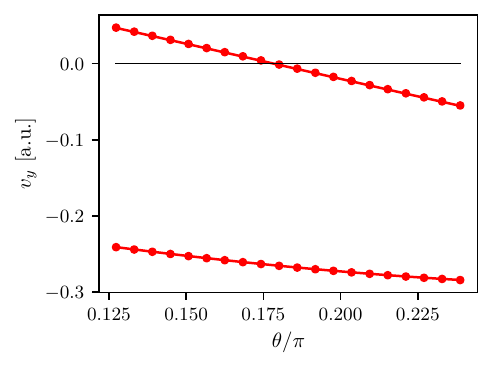}
\caption{Velocities of the two $k_y=0$ Majorana edge modes as functions of the polar angle $\theta$ of the N\'eel vector. 
Solid curves are the continuum result of Eq.~(\ref{vel});
symbols are obtained from full tight-binding ribbon spectra. 
The zero crossing of one branch defines the boundary-reconstruction angle $\theta_c$; 
the other branch keeps the same sign of velocity in the shown interval. 
Parameters are $\mu=-2.6$, $b_1=0.8$, $t=-0.5$, $t_1=0.15$, $\alpha=0.3$,
$\phi=0$, and $\Delta=0.3$; the tight-binding ribbon has width $W=100$.}

\label{an_num}
\end{figure}

\begin{figure}
\centering
\hskip -.5cm
\includegraphics[width=\columnwidth]{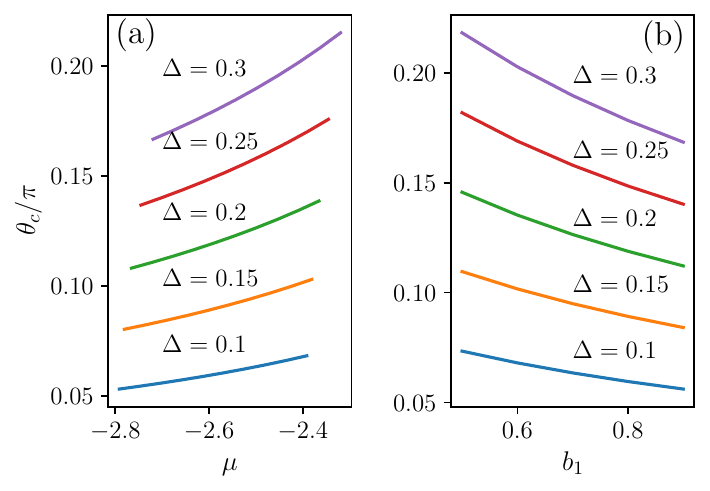}
\caption{Boundary-reconstruction angle $\theta_c$, defined by the zero of one $k_y=0$ Majorana-edge-mode velocity, 
as a function of (a) chemical potential $\mu$ and  (b) hopping anisotropy $b_1$ for several values of $\Delta$. 
The fixed parameters are $b_1=0.8$ in panel (a), $\mu=-2.6$ in panel (b), 
and $t_1=0.15$, $t=-0.5$, $\alpha=0.3$, and $\phi=0$ in both panels. 
The bulk gap was checked for every parameter set; only cases in which the bulk remains gapped at $\theta_c$ are shown.}

\label{thetac}
\end{figure}

Dependence of central Majorana crossings' velocities on the N\'eel-vector direction determined using (\ref{vel}) is presented in Fig.~\ref{an_num}. A comparison with numerical values obtained from the corresponding tight-binding band structures is also given. Their close agreement shows that the continuum approximation captures the edge reconstruction of the tight-binding model for a certain angle $\theta_c\in[0,\pi/2)$ corresponding to velocity $v_y^{(2)}(\theta=\theta_c)=0$. It turns out this edge-reconstruction angle $\theta_c$ depends monotonically on $\mu$ [Fig.~\ref{thetac}(a)], $b_1$ [Fig.~\ref{thetac}(b)] and $\Delta$, at least in the considered ranges. In particular, $\theta_c$ rises strongly with increasing superconducting pair potential $\Delta$. Only parameter sets for which the bulk remains gapped at $\theta_c$ are included in Fig.~\ref{thetac}.
 

\section{Implications for thermal and electrical transport}\label{sec4}

\begin{figure}
\centering
\includegraphics[width=\columnwidth]{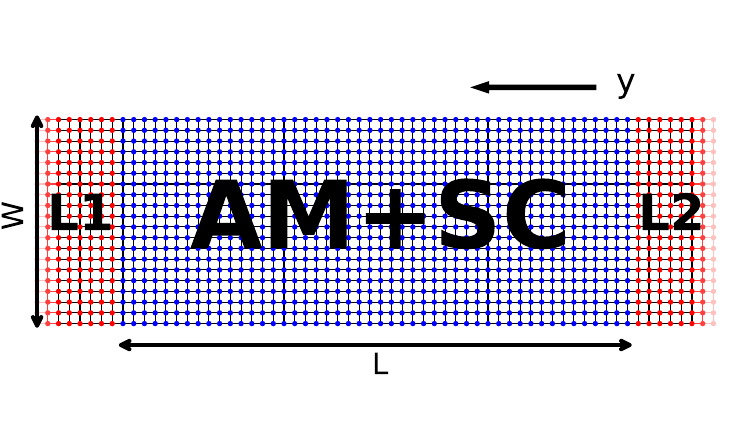}
\caption{Geometry used for the thermal and electrical transport calculations. 
Normal altermagnetic leads L1 and L2 are attached to a central altermagnetic region with proximity-induced superconductivity (AM+SC). 
The superconducting segment has length $L$ along the transport direction and width $W$.}

\label{tr1}
\end{figure}

The described dependence of edge states on the N\'eel-vector direction of the altermagnetic layer turns out to have a visible impact on electrical and thermal conductance of an altermagnet-superconductor hybrid. Indeed, let us consider a system such as in Fig.~\ref{tr1} -- a two-dimensional $L\times W$ altermagnetic lattice with proximity-induced superconductivity, obtained e.g. by depositing a superconducting layer on top (AM+SC on Fig.~\ref{tr1}), and two leads (L1, L2) on the sides to form a junction. We assume both leads are described by Hamiltonians with the same parameters, as the scattering region (including chemical potential), but without superconductivity $(\Delta_{\mathrm{leads}}=0$). This seems to be a valid choice, since a natural way to experimentally prepare such a structure could be to sputter a superconducting material on a middle part of a larger altermagnetic layer. 
\begin{figure*}[t]
    \centering
    \includegraphics[width=\textwidth]{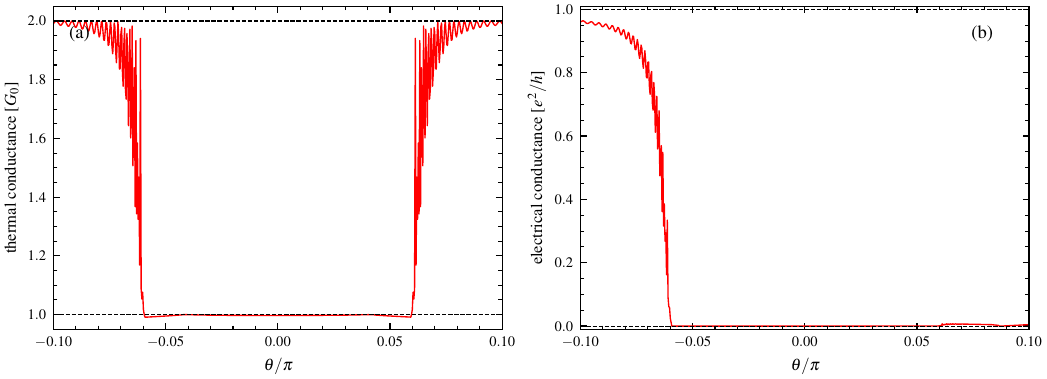}
    \caption{Thermal conductance $G_{\mathrm{th}}$ (a) and electrical conductance $G_{\mathrm{el}}$ (b) of the AM--(AM+SC)--AM junction 
    in Fig.~\ref{tr1} as functions of the N\'eel-vector orientation. 
    For $|\theta|<\theta_c$, $G_{\mathrm{th}}$ is close to the one-channel value $G_0$ and $G_{\mathrm{el}}$ is nearly zero. 
    Beyond the boundary reconstruction, $G_{\mathrm{th}}$ approaches the two-channel scale $2G_0$ with superimposed oscillations, 
    while the charge conductance becomes strongly directional. 
    Negative plotted $\theta$ denotes polar angle $|\theta|$ with $\phi=\pi$. 
    Parameters are $\mu=-2.6$, $b_1=0.8$, $t=-0.5$, $t_1=0.15$, $\alpha=0.3$, $\Delta=0.1$, $L=200$, and $W=600$.}
    
    \label{fig8} 
\end{figure*}

Similarly to \cite{DonisVela:2021_NewJPhys}, L1 is kept at some constant potential $V>0$ while SC and L2 are grounded (the superconductor is directly connected to a charge reservoir due to this three-terminal configuration, so we do not measure any supercurrent here, just the quasiparticle processes). Also, $k_{\mathrm{B}}T,eV\ll \Delta$, so the only quasiparticle excitations taking part in electrical transport are the topological states at the Fermi level. Then current $I$ through L2 can be measured, leading to the electrical conductance $G_{\mathrm{el}}=I/V$. Recall that we work in the regime of uncoupled edge states, $W\gg\xi_i$ ($\xi_i$ being the decay lengths of Majorana modes at $k_y=0$ or the additional modes at $k_y\neq 0$ if $|\theta|>\theta_c$ into bulk). Also, $L$ is assumed to be much larger than the decay length $\tilde{\xi}$ (the coherence length) of electron modes from L1 into the scattering region in Andreev-type processes like crossed Andreev reflection \cite{Islam:2017_PRB,Das:2024_PRB} ($\propto\exp(-y/\tilde{\xi})$), so that no tunneling of electrons from L1 to L2 is present, and the only source of $G_{\mathrm{el}}$ is transport through edge states. In the same system, thermal conductance $G_{\mathrm{th}}=\Phi_Q/\delta T$ due to edge states can be measured if a temperature difference is applied between L1 and L2. In both thermal and electrical transport, any disorder effects are neglected.

Given the described assumptions, the conductances $G_{\mathrm{el}},G_{\mathrm{th}}$ can be expressed as \cite{DonisVela:2021_NewJPhys}
\begin{eqnarray}
    G_{\mathrm{th}}=\underbrace{\frac{\pi^2k_{\mathrm{B}}^2T}{6h}}_{G_0}\mathrm{Tr}(t^{\dagger}t); \,\,\,\, G_{\mathrm{el}}=\frac{e^2}{h}\mathrm{Tr}(t_{ee}^{\dagger}t_{ee}-t_{he}^{\dagger}t_{he}),
\end{eqnarray}
where $t$ is the transmission matrix from L1 to L2 for $E=0$ (Fermi level), and $t_{ee,he}$ are corresponding transmission matrices of an electron from L1 to L2 as an electron and as a hole, respectively. 

The edge spectra discussed in Sec.~\ref{sec3} lead to a simple expectation for transport through the junction in Fig.~\ref{tr1}. For $|\theta|<\theta_c$, there are two central Majorana crossings with opposite signs of velocity, one on each edge. In the ideal-transmission limit, we therefore expect $G_{\mathrm{th}}=G_0$ and $G_{\mathrm{el}}=0$, since these states carry no electrical charge. For $|\theta|>\theta_c$, there are two modes propagating from L1 to L2, so the corresponding thermal-conductance scale is $2G_0$. A finite electrical conductance is allowed when the two finite-momentum states propagate from L1 to L2, since they have nonzero charge expectation values. Their coexistence on the same edge can be interpreted as a charge-carrying Dirac mode formation, similarly to \cite{DonisVela:2021_NewJPhys}. This change in ballistic channel counting does not imply a change of the bulk Chern number.

A tight-binding calculation similar to that described earlier was performed using the KWANT package \cite{kwant} to determine $G_{\mathrm{th}}(\theta),G_{\mathrm{el}}(\theta)$. Its results are shown in Fig.~\ref{fig8}. Positive $\theta$ corresponds to $\phi=0$, while negative plotted $\theta$ represents spherical coordinates $|\theta|$ and $\phi=\pi$. As expected, the thermal conductance changes from approximately $G_0$ toward the two-channel scale $2G_0$ as $|\theta|$ exceeds $\theta_c$. Also, an appreciable electrical conductance appears for one sign of $\theta$ when $|\theta|>\theta_c$, as discussed below. We therefore conclude that the N\'eel-vector dependence of edge states' properties in AM-SC hybrids is potentially detectable by transport measurements.

Several additional features of Fig.~\ref{fig8} merit comment. 
As in the Fu--Kane structure of Ref.~\cite{DonisVela:2021_NewJPhys}, the electrical conductance is strongly asymmetric under $\theta\to-\theta$. Tight-binding calculations show that this transformation reverses the propagation direction of both finite-momentum modes. Consequently, these modes connect L1 to L2 for only one sign of $\theta$. For the parameters of Fig.~\ref{fig8}, $G_{\mathrm{el}}$ approaches $e^2/h$ for $\theta<0$, whereas it remains below approximately $0.02e^2/h$ for $\theta>0$. The small residual conductance depends on the contacts: it disappears in a calculation with strongly doped leads and modified transverse hopping (method analogous to case $\mu_{\mathrm{lead}}\gg\mu$ in \cite{DonisVela:2021_NewJPhys}). Reversing the transmission direction, that is calculating transmission in an identical system, but from L2 to L1, interchanges the conducting and nonconducting configurations. Thus, within the idealized model, the device exhibits strongly nonreciprocal topological charge transport.

Finally, the transition of conductances between $|\theta|<\theta_c$ and $|\theta|>\theta_c$ regimes is not step-like -- for $|\theta|>\theta_c$, an oscillatory behavior of $G_{\mathrm{th}}$ and $G_{\mathrm{el}}$ is visible. We will elaborate on this phenomenon in the next section.

\section{Fabry-Pérot type conductance oscillations}\label{sec5}

Figure~\ref{fig8} shows oscillations of both the thermal and electrical conductances for $|\theta|>\theta_c$. We attribute them to Fabry--P\'erot-type interference. A finite-momentum zero-energy mode can be reflected at an interface with a normal lead, converted into the counterpropagating central Majorana mode with $k_y=0$, and subsequently reflected again into a finite-momentum mode. Repetition of this process produces interfering trajectories along the same edge of the superconducting region.

Depending on the value of $k_y$, which depends on the N\'eel-vector angle $\theta$, interference of various modes appearing on the edge of the scattering region can lead to either a drop or an increase in $G_{\mathrm{th}}$ and $G_{\mathrm{el}}$. Combining the square-root dependence $|k_y|\simeq\mathcal A\sqrt{|\theta|-\theta_c}$ derived in Sec.~\ref{sec3} with the constructive-interference condition $|k_y|L=2\pi n$ of the simple model described in Appendix~\ref{seca2} leads to the following sequence of absolute angles for which $G_{\mathrm{th}}$ and $G_{\mathrm{el}}$ reach local maxima:
\begin{eqnarray}\label{th}
|\theta_n|=\theta_c+\left(\frac{2n\pi}{\mathcal{A} L}\right)^2,
\end{eqnarray}
where $n=1,2,3,...$, $L$ is the length of the scattering region and $\mathcal{A}$ is a constant coefficient determined by the edge dispersion near $\theta_c$.

\begin{figure}
\centering
\hskip -.5cm \includegraphics[width=0.45\textwidth]{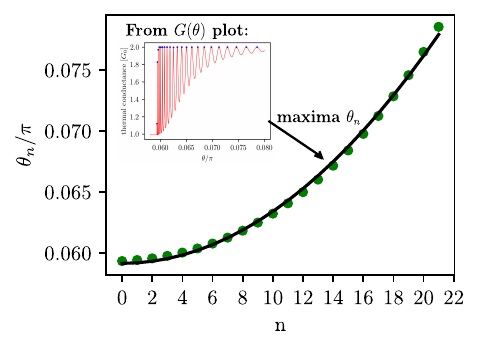}
\caption{Absolute N\'eel-vector angles $|\theta_n|$ at successive maxima of the thermal-conductance oscillations. 
Symbols are extracted from a denser angular scan with the same model parameters as in Fig.~\ref{fig8}; 
the solid curve is the quadratic law in Eq.~(\ref{th}), obtained by combining the square-root edge dispersion
$k_y\propto\sqrt{|\theta|-\theta_c}$ with the Fabry--P\'erot phase condition $k_yL=2\pi n$. 
The fit gives $\mathcal A\approx2.71$.}

\label{interf}
\end{figure}

Figure~\ref{interf} presents the absolute values of $\theta_n$ corresponding to thermal conductance maxima obtained from a denser angular scan with the same parameters as in Fig.~\ref{fig8}. Equation~(\ref{th}) was fitted to the data, with $\theta_c$ and $\mathcal{A}$ serving as free parameters. We conclude that the considered simple model correctly predicts the quadratic dependence of $|\theta_n|$ on $n$. The fitted value of $\mathcal{A}\approx 2.71$ agrees within $3\%$ with the value $\approx2.78$ obtained independently from the edge spectrum in Appendix~\ref{seca2} for the same set of parameters. This agreement supports the interpretation of the oscillations as interference of the edge modes created by the same reconstruction. Let us also clarify that an analogous analysis of maxima of $G_{\mathrm{el}}$ instead of $G_{\mathrm{th}}$ leads to an almost identical value of $\mathcal A$.

The interference model (\ref{th}) also predicts correctly the dependence of conductance maxima on the length of the scattering region, which was verified directly by performing the tight-binding calculation described above for various $L$.

\section{Conclusions and outlook}\label{sec6}

We have demonstrated that the properties of topological states in altermagnet-superconductor hybrids are strongly dependent on the direction of the N\'eel vector encoding the orientation of lattice spins. Changing the N\'eel vector has an impact on the velocities, directions of propagation, and even the number of zero-energy edge crossings; for the boundary reconstruction studied here, the bulk remains gapped and its Chern number is unchanged.
This establishes $\mathbf{N}$, experimentally controllable by e.g. a magnetic field or, possibly, a supercurrent, as a parameter useful for manipulating Majorana edge states emerging in altermagnetic structures. 
The edge reconstruction -- emergence of additional particle-hole-related finite-momentum crossings at the Fermi level -- for proper directions of $\mathbf{N}$ can further be probed by transport measurements. We have shown both thermal and electrical conductances of an AM-(AM+SC)-AM junction to be strongly N\'eel-vector dependent, with a directional electrical response and Fabry-P\'erot oscillations in both conductances.

Although the presented results are model-based and do not refer to parameters of specific materials, it is worth discussing possible experimental realizations of the analyzed hybrid structures. Numerous 2D $d$-wave altermagnetic layers have recently been experimentally realized (see e.g. \cite{Asai:2026_PRM,Wei:2025_PRM}) or theoretically predicted by ab initio calculations (including AgF$_2$, RuF$_4$, VF$_4$, OsF$_4$, V$_2$ClBrI$_2$O$_2$, OsNNaSCl$_5$ \cite{Sodequist:2024_APL}). Among these candidates, AgF$_2$, RuF$_4$, and VF$_4$ may be obtained by exfoliating their experimentally known van der Waals bulk counterparts. For semiconducting candidates, gate control of the chemical potential $\mu$ could allow access to different topological regimes in an AM-SC hybrid (Fig.~\ref{tpd}).
The magnitude of altermagnetic spin-splitting, exceeding 200$\,$meV in some cases, can be substantially larger than the SOC-induced magnetic-anisotropy energy, as illustrated by RuF$_4$ \cite{Sodequist:2024_APL}. 
This distinction between electronic and orientational energy scales motivates N\'eel-vector control while retaining substantial spin-splitting, although its experimental implementation depends on the anisotropy landscape and the available fields or torques.
Finally, the space groups of these materials, such as P2$_1/$c, suggest that $b_1$ may be either intrinsically different from unity or tunable by strain. Values of $b_1$ achievable through strain or piezoelectric coupling may be closer to unity than those used in the calculations.
However, the phase-boundary expressions in Eqs.~(\ref{2}) and (\ref{3}) also show that reducing $\Delta/|t|$ allows the nontrivial parameter region to extend closer to the isotropic limit along the parameter path considered here. Since proximity-induced superconducting gaps are typically small compared with the electronic bandwidth, the required hopping anisotropy can therefore be substantially weaker than in the illustrative calculations above.

Finally, we note that the results presented here concern a representative model with $d$-wave altermagnetic spin splitting and $s$-wave superconducting pairing. Analogous phenomena in $g$- or $i$-wave altermagnets or in systems with more complex proximity-induced superconducting order remain an interesting possibility for future studies.

\section*{Data availability}
The numerical data and Python scripts used to reproduce the plots in this manuscript are available in the Zenodo repository~\cite{am_sc_data}. The simulation code and additional supporting data are available from the authors upon reasonable request.

\begin{acknowledgments}
D. B. acknowledges support from the National Science Center (Poland) OPUS Grant No. 2021/42/B/ST3/04475; T. D. acknowledges support from the Foundation for Polish Science project “MagTop” (No. FENG.02.01-IP.05-0028/23) co-financed by the European Union from the funds of Priority 2 of the European Funds for a Smart Economy Program 2021-2027 (FENG).
\end{acknowledgments}

\appendix 

\section{Details of analytical calculations}\label{seca1}
The explicit form of Eq.~(\ref{schr}) reads
\begin{align}\label{app1}
&\tau_z(t\sigma_0-t_1(\sin(\theta)\sigma_x+\cos(\theta)\sigma_z))\Psi''(x)+i\alpha\tau_z\sigma_y\Psi'(x)\\&+(\Delta\tau_y\sigma_y\nonumber+\tau_z\sigma_0\beta-4t_1\tau_z(\sin(\theta)\sigma_x+\cos(\theta)\sigma_z))\Psi(x)=0,
\end{align}
where $\beta$ was defined as $2t(3-b_1)-\mu$, and $\Psi$ is the edge state's four-component wavefunction (it depends only on $x$ since $k_y=0$ was assumed). By multiplying (\ref{app1}) by $\tau_z$ and changing the basis using a unitary matrix $\mathcal S:=(\tau_z+\tau_x)\sigma_0/\sqrt{2}\in\mathrm{SU(4)}$, we arrive at
\begin{align}\label{app2}
&(t\sigma_0-t_1(\sin(\theta)\sigma_x+\cos(\theta)\sigma_z))\Psi''(x)+\mathrm{i}\alpha\sigma_y\Psi'(x)\\\nonumber&+(-\mathrm{i}\Delta\tau_z\sigma_y+\beta\sigma_0-4t_1(\sin(\theta)\sigma_x+\cos(\theta)\sigma_z))\Psi(x)=0,
\end{align}
where $\Psi$ is now written in the new basis, spanned by Majorana-type eigenstates of $\mathcal S$. 

We now assume the system spans from $x=0$ to $\infty$ (large $W$ approximation) and assume $\Psi(x)$ of the form $\propto\exp(\lambda x)\Psi_0$, $\Re(\lambda)<0$. This will lead to the velocity of one of the edge states ($j=2$ in (\ref{vel})); the other one ($j=1$) can be obtained analogously by assuming $x\in(-\infty,0]$ and $\Re(\lambda)>0$. Formulas in the main text are written in a general form describing both $j=1,2$. Eq. (\ref{app2}) gives $\mathrm{diag}(A(\Delta),A(-\Delta))\Psi_0=0$, $A(\Delta)=(t\sigma_0-t_1(\sin(\theta)\sigma_x+\cos(\theta)\sigma_z))\lambda^2+\mathrm{i}\alpha\sigma_y\lambda-\mathrm{i}\Delta\sigma_y+\beta\sigma_0-4t_1(\sin(\theta)\sigma_x+\cos(\theta)\sigma_z)$. An explicit calculation shows that $A(\pm\Delta)$ has a nontrivial kernel, if and only if $\lambda\in\Lambda_2(\pm\Delta)$; then the space of solutions for $\Psi_0$ is spanned by (cf. (\ref{35}))
\begin{eqnarray}
\Psi_{0}^{\lambda,+\Delta}:=\left(\begin{array}{cc}  1\\0\end{array}\right)\otimes\mathbf{u}_{\lambda,+\Delta},\,\Psi_{0}^{\lambda,-\Delta}:=\left(\begin{array}{cc}  0\\1\end{array}\right)\otimes\mathbf{u}_{\lambda,-\Delta}.
\end{eqnarray}
The general solution $\Psi(x)$ to (\ref{app2}) is therefore  
\begin{align}\label{psi}
\sum\limits_{\lambda\in\Lambda_2(\Delta)}\xi_1^{(\lambda)}\exp(\lambda x)\Psi_{0}^{\lambda,+\Delta}+\sum\limits_{\lambda\in\Lambda_2(-\Delta)}\xi_2^{(\lambda)}\exp(\lambda x)\Psi_{0}^{\lambda,-\Delta}.
\end{align}
To determine coefficients $\xi_{1,2}^{(\lambda)}$, boundary condition $\Psi(x=0)=0$ and normalization $\langle\Psi|\Psi\rangle=1$ (where integration is performed along the $x$ direction only) must be imposed. Since $\lambda\in\Lambda_{1,2}(\pm\Delta)$, if and only if $-\lambda\in\Lambda_{2,1}(\mp\Delta)$, one can deduce that only one of the sums in (\ref{psi}), the one corresponding to three-element set $\Lambda_2(\pm\Delta)$, can be nontrivial due to the boundary condition. We denote the corresponding coefficients $\xi^{(\lambda)}_{...}$ simply by $\xi^{(\lambda)}$. A direct calculation shows (\ref{uklad}), (\ref{normalisation}) are then satisfied.

Having determined the wavefunction $\Psi(x)$ of the Majorana state, we can compute its velocity using the well-known Hellmann-Feynman theorem
\begin{align}
v_y=\langle\Psi|\frac{\mathrm{d}}{\mathrm{d}k_y}\left.\mathcal H^{\mathrm{(cont.)}}_\text{{BdG}}\left(\pi-\mathrm{i}\partial_x,k_y\right)\right|&_{k_y=0}|\Psi\rangle\\\nonumber&=-\alpha\langle\Psi|\tau_0\sigma_x|\Psi\rangle,
\end{align}
which is (\ref{vel0}) (notice $\tau_0\sigma_x$ has the same form in the standard basis and the basis of eigenstates of $\mathcal S$). Plugging in the calculated Majorana wavefunction $\Psi(x)$, (\ref{vel}) can be obtained.

\section{Model of Fabry-Pérot oscillations}\label{seca2}

Consider the finite-momentum zero-energy edge mode with $k_y>0$ (or, equivalently, $-k_y<0$) present for $|\theta|>\theta_c$, choosing the sign of $\theta$ for which it travels from L1 towards L2. 
It can then be backscattered from the boundary of AM+SC, so that it propagates as a central Majorana mode with zero quasimomentum from the boundary of L2 towards L1 and then possibly as a finite-momentum edge mode (with quasimomentum $k_y$ or $-k_y$) back from the boundary of L1 towards L2; this process can then repeat any number of times before the mode leaves the superconducting region to arrive at L2. We model this situation by a simple analogy to classical wave optics; that is, we assume that when finally being transmitted to L2, the mode has acquired an additional phase $\exp(\mathrm{i}k_yLn)$, $n$ being an integer. Now, the interference of processes corresponding to different $n$s is constructive if $k_yL$ is a multiple of $2\pi$.

\begin{figure}
\centering
\includegraphics[width=0.45\textwidth]{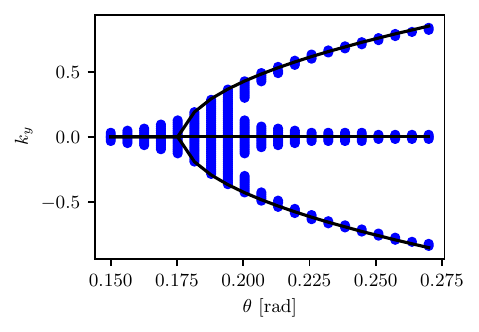}
\caption{Zero-energy crossing momenta extracted from tight-binding
ribbon spectra as functions of N\'eel-vector angle. The ribbon has width
$W=100$ and the remaining parameters are the same as in Fig.~\ref{fig8}.
The solid curve follows the square-root scaling predicted by the local
edge-dispersion expansion, $|k_y|=\mathcal A\sqrt{|\theta|-\theta_c}$,
with $\mathcal A\approx2.78$. The visible spread of points, especially
near $\theta_c$, results from the numerical criterion $|E|\leq0.001$
used to identify zero-energy states. Only $k_y\geq0$ was calculated
explicitly; the negative-$k_y$ points were added using particle--hole
symmetry.}

\label{appb}
\end{figure}

To test the square-root dependence derived in Sec.~\ref{sec3} and determine its coefficient $\mathcal A$, we extract from the tight-binding calculations of infinite ribbons' band structures described in the main text the approximate values of quasimomenta $k_y$ corresponding to all states present at the Fermi level $E=0$ for various $\theta$. 
The result of such a calculation is presented in Fig.~\ref{appb}. A fit of this square-root dependence to the numerical data,
\begin{eqnarray}\label{ky}
k_y\in\left\{\begin{array}{ll}\{0\,,\,\pm\mathcal{A}\sqrt{|\theta|-\theta_c}\},&|\theta|>\theta_c,\\\{0\}, & |\theta|<\theta_c,\end{array}\right.
\end{eqnarray}
leads to $\mathcal{A}\approx2.78$ for the given values of model parameters, which are the same as those used in the conductance calculations. Plugging in the $k_y(\theta)$ dependence from (\ref{ky}) into the described condition $k_yL=2\pi n$, $n\in \{0,\pm1,\pm2,...\}$, Eq.~(\ref{th}) from the main text is recovered. 

\section{Remarks on the Chern number values}\label{seca3}

\begin{figure*}[t]
    \centering
    \includegraphics[width=\textwidth]{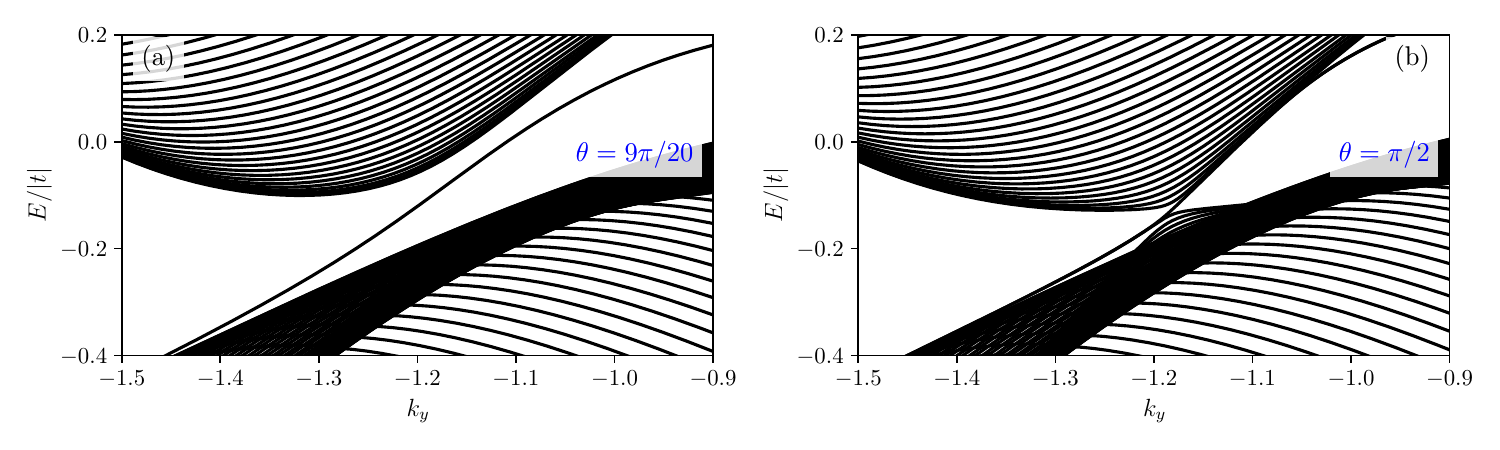}
    \caption{Ribbon spectra near an in-plane N\'eel-vector orientation, calculated as in Fig.~\ref{bands}. 
    (a) $\theta=9\pi/20$ and (b) $\theta=\pi/2$. 
    The excitation gap closes on approaching the in-plane orientation, 
    separating the two disconnected gapped N\'eel-vector sectors discussed in Appendix~\ref{seca3}.
    The spectrum for $\theta=11\pi/20$ is identical to that for $\theta=9\pi/20$ and is not shown; 
    symmetry-related features also occur at positive $k_y$.}

\label{appc}
\end{figure*}

We restrict the discussion to $\mathbf{b}=0$. The gap-closing conditions at $X$ and $Y$ are independent of the N\'eel-vector orientation. Consequently, changing $\mathbf{N}$ cannot change the Chern number as long as the bulk remains gapped. A continuous path from $\theta<\pi/2$ to $\theta>\pi/2$, however, necessarily crosses a gapless region. The two disconnected gapped regions on the N\'eel-vector sphere --- one containing $\theta=0$ and the other $\theta=\pi$ --- can therefore have opposite Chern numbers. For an in-plane N\'eel vector ($\theta=\pi/2$), the bulk density of states at the Fermi level is nonzero and the Chern number is undefined.
Figure~\ref{appc} illustrates the closing of the excitation gap as $\theta$ approaches $\pi/2$.

\vskip .1cm

\bibliographystyle{apsrev4-2}
\bibliography{altermagnets-superconductivity}

\end{document}